\documentclass[a4paper]{article}

\usepackage{epsfig,amsmath,amsfonts,amssymb,setspace,multirow,textcomp}
\usepackage[T1]{fontenc}
\usepackage{fancyhdr}

\fancypagestyle{firstpage}{
    \fancyhf{}
    \fancyhead[L]{%
        \footnotesize Advances in Astronomy and Space Physics
    }
    \fancyhead[R]{%
        \footnotesize Accepted manuscript
    }
    \fancyfoot[C]{\small\thepage}

}

\makeatletter

\renewcommand{\section}{%
    \@startsection{section}{1}{0pt}%
    {-2.5ex plus -1ex minus -.2ex}%
    {1.2ex plus .2ex}%
    {\normalfont\large\scshape}%
}

\makeatother

\renewenvironment{thebibliography}[1]
{%
    \begin{oldthebibliography}{#1}
    \setlength{\parskip}{0ex}
    \setlength{\itemsep}{0ex}
}
{%
    \end{oldthebibliography}
}

\usepackage{enumerate}
\usepackage{caption}
\usepackage{cases}
\usepackage{multicol}
\usepackage{cite}
\usepackage{hyperref}
\usepackage{ulem}

\hypersetup{
    colorlinks = true,
    citecolor = {blue},
    urlcolor = {blue},
    linkcolor = {blue}
}

\begin{document}

\fontsize{11}{11}\selectfont

\title{%
    \Large\bfseries
    HD155358: A Metal-poor Star’s Quest for a Home in the Milky Way
}

\author{%
    \textsl{
        D.\,C.~Çınar$^{1}$%
        \thanks{\texttt{denizcennetcinar@gmail.com}},
        S.\,Bilir$^{2}$,
        T.\,Şahin$^{3}$,
        O.\,Plevne$^{2}$
    }
}

\date{\vspace*{-6ex}}

\maketitle

\thispagestyle{firstpage}


\begin{center}
{\footnotesize

$^{1}$Programme of Astronomy and Space Sciences,
Institute of Graduate Studies in Science,
Istanbul University, 34116, Istanbul, T\"{u}rkiye\\

$^{2}$Department of Astronomy and Space Sciences,
Faculty of Science,
Istanbul University, 34119, Istanbul, T\"{u}rkiye\\

$^{3}$Department of Space Sciences and Technologies,
Faculty of Science,
Akdeniz University, 07058, Antalya, T\"{u}rkiye

}
\end{center}


\begin{center}
{\footnotesize\itshape
Received 17 August 2026;
revised 2 November 2026;
accepted 7 December 2026
}
\end{center}

\begin{abstract}
In this study, we present a detailed astrophysical and kinematic characterisation of the high-proper-motion star HD 155358 to investigate its possible Galactic origins. By combining ground-based high-resolution spectroscopy obtained with the NARVAL high-resolution spectropolarimeter, precise astrometric and photometric data from Gaia Data Release 3, and Spectral Energy Distribution modelling, we determine the star's fundamental parameters. Our Local Thermodynamic Equilibrium spectral analysis, complemented by MCMC-based isochrone fitting, yields an effective temperature of $T_{\mathrm{eff}} = 5920 \pm 105$ K, a surface gravity of $\log g = 4.23 \pm 0.20$ cgs, a metallicity of $[\mathrm{Fe/H}] = -0.59 \pm 0.09$ dex, and an age of $12.05 \pm 0.70$ Gyr. Based on its combined kinematic, orbital, and chemical properties, HD 155358 is consistent with the Galactic thick-disk population. To investigate its dynamical history, we integrated the stellar orbit backward in time and examined potential encounters with Galactic globular clusters. Our analysis reveals a strong spatial ($P(\theta) = 95\%$) and kinematic ($P(v) = 86\%$) association with the bulge globular cluster NGC 5927. The combined spatial and kinematic association measure of $82\%$ identifies NGC 5927 as the strongest dynamical candidate among the examined clusters. However, this value does not represent a formally calibrated probability of common origin, and the possible association should be interpreted with caution. These findings highlight the potential contribution of globular cluster escapees to the Galactic field-star population.\\[1ex]{\bf Key words:} (Galaxy:) solar neighbourhood, stars: abundances, stars: kinematics and dynamics
\end{abstract}

\begin{multicols}{2}
\section*{\sc introduction}

Older stellar populations in the Milky Way are vital tracers of the Galaxy's early formation and chemical enrichment history. The atmospheres of metal-poor stars preserve the nucleosynthetic signatures of the primordial gas clouds from which they formed, heavily influenced by the ejecta of the first generations of massive stars (e.g., Population III). Analysing the chemical abundances, ages, and kinematic properties of these stars provides an observational framework to test theoretical models of Galactic chemical evolution and nucleosynthesis \cite{Freeman2002, Beers2005, Frebel2015}. Furthermore, the orbital dynamics of metal-poor stars residing in the solar neighbourhood offer crucial insights into the hierarchical assembly of the Milky Way, revealing past accretion events, radial migrations, and the dynamic history of the Galactic halo and thick disk components \cite{Bonaca2017, DiMatteo2019}.

In recent years, the origin of isolated, highly kinematic metal-poor stars in the solar neighbourhood has become a focal point of Galactic archaeology. Many of these stars exhibit orbital characteristics and chemical abundance patterns suggesting they did not form in situ, but rather were dynamically ejected or tidally stripped from ancient stellar systems such as globular clusters (GCs) \cite{Kane2025, Phillips2022, Savino2019, Xu2024}.

In our recent foundational study \cite{Cinar2025}, we presented a comprehensive, multi-method investigation of four metal-poor G-type main-sequence stars. By integrating high-resolution spectroscopy, Gaia astrometry, and dynamical orbit modelling, we successfully linked three of those field stars to specific bulge and halo GCs. Building upon the methodological framework established in that work, the current study focuses on a single case study to further investigate the dynamical ejection mechanisms of metal-poor field stars.

The primary objective of this paper is to determine the fundamental parameters of HD 155358 with high precision and investigate its dynamical history to identify its possible birthplace. The paper is organised as follows: Section 2 describes the observational data, including Gaia DR3 astrometry and photometry, interstellar extinction correction, and high-resolution spectroscopy. Section 3 presents the analysis methods, including spectral energy distribution (SED) fitting, spectral analysis, isochrone-based age determination, and Galactic orbit calculations. Finally, Section 4 summarises the main results, compares them with previous studies, discusses the Galactic population of HD 155358, and examines its possible origin from a GC.

\section*{\sc Data}

HD~155358 is a G-type, high proper-motion (HPM), metal-poor main-sequence star with high-quality astrometric and spectroscopic data. The target was cross-matched with the Gaia Data Release 3 (DR3; \cite{GaiaDR3}) catalogue, and spectroscopic binarity was excluded using the SIMBAD database \cite{Wenger2000}. To ensure reliable astrometric measurements, we adopted a renormalised unit weight error (RUWE) threshold of 1.4 following \cite{Lindegren2021}. HD~155358 has a RUWE value of $0.934$, indicating a reliable single-star astrometric solution. Its surface gravity ($\log g > 4.0$ cgs) and high-resolution spectrum further support its suitability for spectroscopic analysis. The analysis uses Gaia three-band photometry ($G$, $G_{\rm BP}$, and $G_{\rm RP}$), astrometric parameters, and radial velocity. The star is located at $\alpha = 17^{\rm h}09^{\rm m}34^{\rm s}.33$ and $\delta = +33^\circ21'17''.63$, with proper motions of $\mu_{\alpha}\cos\delta = -222.217 \pm 0.013$ mas,yr$^{-1}$ and $\mu_{\delta} = -215.865 \pm 0.015$ mas,yr$^{-1}$, a trigonometric parallax of $\varpi = 22.921 \pm 0.013$ mas, corresponding to a distance of $d = 43.63 \pm 0.02$ pc using $d({\rm pc}) = 1000/\varpi({\rm mas})$, and a radial velocity of $V_{\rm R}=-9.24 \pm 0.12$ km,s$^{-1}$.

To accurately place the star on the colour-magnitude diagram (CMD) and determine its absolute magnitude ($M_{\rm G}$), interstellar extinction was accounted for. The extinction coefficients $(A_{\lambda}/A_{\rm V})$ for the Gaia photometric bands $G$, $G_{\rm BP}$, and $G_{\rm RP}$ were used to correct each filter \cite{Canbay2023}. Based on 3D dust maps \cite{Green2019}, the colour excess was found to be $E(B-V) = 0.026^{\rm m}$ , consistent with the star's proximity to the Sun. The absolute magnitude was then calculated using the standard distance relation with the dereddened photometry and astrometric distance.

The spectrum of HD~155358 was retrieved from the PolarBase archive\footnote{\url{http://polarbase.irap.omp.eu/}}, which contains approximately 4700 high-resolution stellar spectra spanning spectral types from O4 to M8 \cite{Petit2014}. The observations were obtained with the Narval high-resolution spectropolarimeter. The spectrum was normalised using the LIME (Line Measurements from ECHELLE spectra; \cite{Sahin2017}) software. LIME was also used to identify spectral lines and determine their atomic parameters, including the Rowland multiplet number (RMT), oscillator strength ($\log gf$), and lower excitation potential (LEP). The corresponding atomic data were adopted from the NIST\footnote{\url{http://physics.nist.gov/PhysRefData/ASD}} and VALD\footnote{\url{http://vald.astro.uu.se}} databases. Most of the identified absorption lines were sufficiently isolated to enable accurate equivalent-width (EW) measurements.
 
\section*{\sc Analysis and Results}

\subsection*{\sc Spectral Energy Distribution Analysis}

SED fitting was performed using the Python package SED Bayesian Model Averaging Fitter (ARIADNE; \cite{Vines2022}). ARIADNE aims to use Bayesian model averaging to incorporate information from various atmospheric model grids to arrive at accurate and precise stellar parameters. In general, luminosity data in the wavelength range $0.1\le\lambda(\mu {\rm m})\le5$ of the electromagnetic spectrum were used to generate the SED fitting of the star. The SED fit yields $T_{\mathrm{eff}} = 5932 \pm 45$ K, $\log g = 4.23 \pm 0.10$ cgs, and $[\mathrm{Fe/H}] = -0.58 \pm 0.20$ dex. These SED-based estimates are in excellent agreement with the values subsequently derived from the LTE/MOOG spectroscopic analysis (see the following Spectral Analysis subsection), and we adopt them only as initial input parameters for that analysis rather than as final results, with the spectroscopic solution taken as the definitive determination of the star's atmospheric parameters.

\subsection*{\sc Spectral Analysis}
We utilised local thermodynamic equilibrium (LTE) ATLAS9 model atmospheres \cite{Castelli2004} to conduct the abundance analysis. We used the MOOG LTE line analysis code \cite{Sneden1974} to calculate the elemental abundances. High-resolution spectroscopic data for HD 155358 were retrieved from the PolarBase archive, utilising spectra obtained with the NARVAL high-resolution spectropolarimeter. 

\begin{figure*}
    \centering
    \includegraphics[width=1\textwidth]{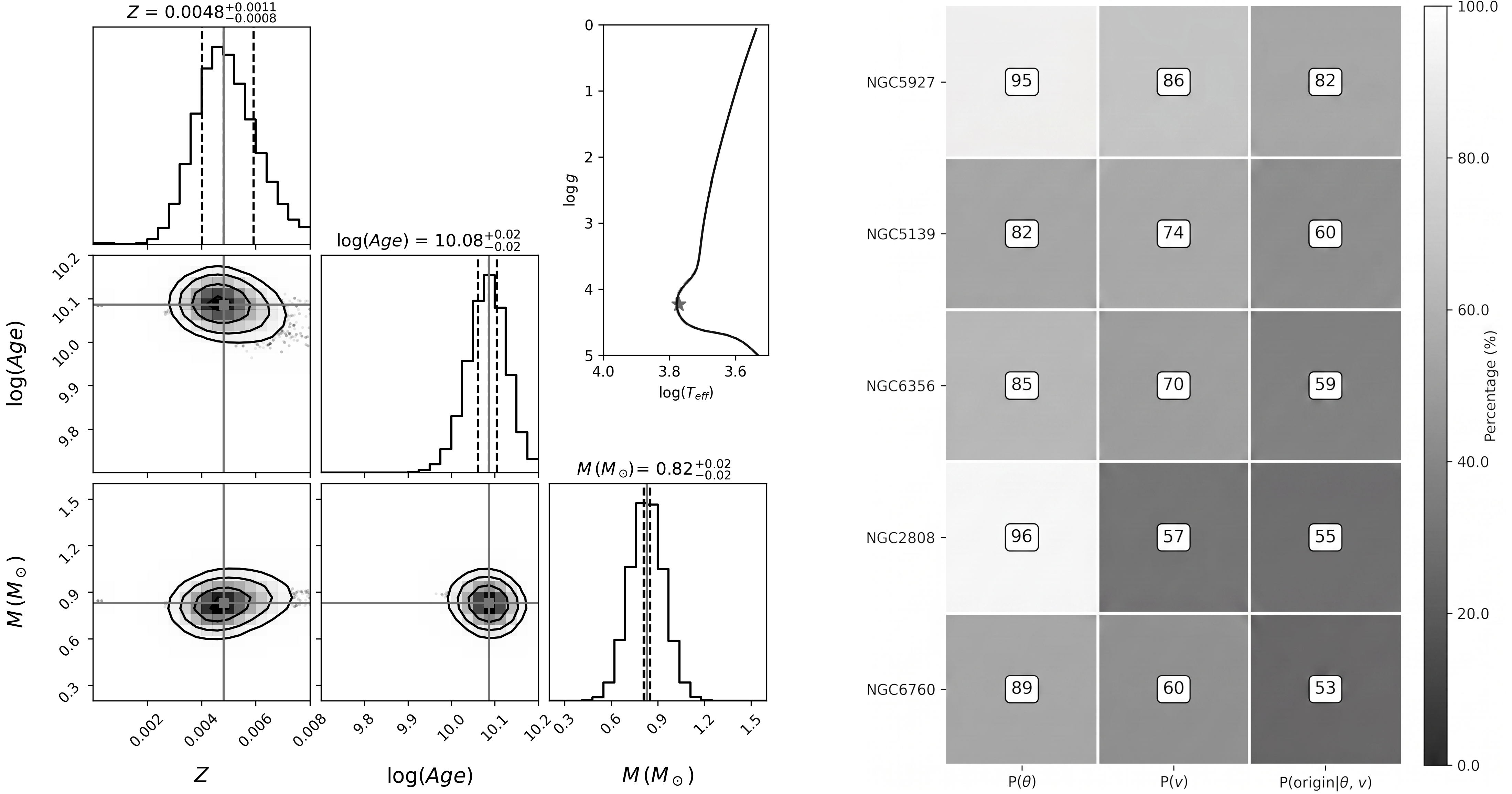}
    \caption{(Left) Posterior distributions from the MCMC sampling for the age, mass, and metallicity estimation of HD 155358. (Right) Probability matrix illustrating the likelihood of HD 155358 encountering various GCs based on spatial and velocity parameters.}
    \label{fig:age_estimation}
\end{figure*}

The effective temperature ($T_{\mathrm{eff}}$) was derived using the excitation balance method, which relies on neutral spectral lines with varying excitation potentials, specifically focusing on Fe I lines. Microturbulence ($v_{\mathrm{mic}}$) is determined by applying the traditional criterion that the abundance of neutral or singly ionised species remains independent of the reduced equivalent width ($EW/\lambda$). For the Fe I lines, the conditions of independence from both the lower-level excitation energy (LEP) and $EW/\lambda$ were simultaneously enforced. Furthermore, $\log g$ was constrained by enforcing the ionisation equilibrium, ensuring that the Fe I and Fe II lines yielded consistent iron abundances. 

The determined $v_{\mathrm{mic}}$ is $1.17$ km s$^{-1}$, which is in excellent agreement with the value derived independently via iSpec ($1.12$ km s$^{-1}$), showing a negligible discrepancy of only $\Delta v_{\mathrm{mic}} = 0.05$ km s$^{-1}$. Excitation and ionisation equilibrium of Fe I and Fe II lines were strictly enforced to constrain the final atmospheric parameters. Our analysis yields $T_{\mathrm{eff}} = 5920 \pm 105$ K, $\log g = 4.23 \pm 0.20$ cgs, and a metal-poor nature with $[\mathrm{Fe/H}] = -0.59 \pm 0.09$ dex. The consistent overlap of Ti and Cr ionisation states alongside Fe lines further validates the robustness of the derived surface gravity and temperature. Using the same set of atmospheric parameters, the Mg abundance was derived from the equivalent widths of available Mg I lines with MOOG, yielding an $\alpha$-element enhancement of $[\mathrm{Mg/Fe}] = 0.16 \pm 0.12$ dex, consistent with the thick-disk membership inferred from the star's kinematics.

\subsection*{\sc Stellar Age Estimation}

Stellar ages were estimated using a Markov Chain Monte Carlo (MCMC) method based on maximum-likelihood estimation and an isochrone grid derived from the PARSEC stellar isochrone library. The Delaunay function from the Python SciPy library was used to perform three-dimensional interpolation among the input parameters, providing a continuous parameter space for the Monte Carlo sampling.

In this procedure, the interpolated isochrone grid was used to compare the observed stellar parameters with their corresponding theoretical values. The grid was constructed as a function of metallicity ($Z$), stellar age ($\tau$), and stellar mass ($M$), and the Delaunay interpolation provided the corresponding model predictions for the observed parameters. The effective temperature ($T_{\mathrm{eff}}$), surface gravity ($\log g$), and absolute magnitude were considered as observational constraints. The agreement between the observed and interpolated model parameters was evaluated using the following log-likelihood function:

\begin{equation}
\log \mathcal{L} =
-\frac{1}{2}
\sum_i
\left(
\frac{\theta_i^{\mathrm{obs}}-\theta_i^{\mathrm{model}}}
{\sigma_i}
\right)^2 .
\end{equation}
Here, $\theta_i^{\mathrm{obs}}$ represents the observed stellar parameters ($T_{\mathrm{eff}}$, $\log g$, and absolute magnitude), while $\theta_i^{\mathrm{model}}$ denotes the corresponding values obtained from the interpolated PARSEC isochrone grid. The term $\sigma_i$ represents the observational uncertainty associated with each parameter. Thus, the observational uncertainties are incorporated into the likelihood function, allowing parameters with different uncertainties to contribute appropriately to the age estimation. The stellar metallicity was converted to a mass fraction of $Z = 0.0048^{+0.0011}_{-0.0008}$.

The MCMC sampling was used to explore the stellar parameter space and obtain the posterior distributions of age and mass from the likelihood function and the adopted parameter priors. Broad parameter ranges were adopted to avoid restricting the solution to narrow intervals and to allow the sampling to cover the relevant region of the PARSEC isochrone grid. Specifically, the age range was set to $6 \leq \log(\tau/\mathrm{yr}) \leq 10.13$, with a grid spacing of 0.05, while the metallicity range covered $0 \leq Z \leq 0.03$, with a step size of 0.0005. The stellar mass was explored within the mass range covered by the isochrone models. The resulting posterior distributions (presented in the left panel of Figure \ref{fig:age_estimation}) reveal a well-constrained age and mass for HD 155358. We derived an age of $\tau = 12.05 \pm 0.70$ Gyr, confirming the star's ancient nature, consistent with a very old Galactic population. The corresponding stellar mass is determined to be $M = 0.82 \pm 0.02\,M_\odot$.

\subsection*{\sc Kinematic and Dynamic Orbit Analysis}

The space-velocity components were computed using the algorithm proposed by \cite{Johnson1987} for the J2000 epoch. To achieve precise space-velocity components, the first-order correction for the Galactic differential rotation was applied. Following the differential rotation correction, the space-velocity components were adjusted for the peculiar motion of the Sun relative to the local standard of rest (LSR) \cite{Coskunoglu2011}. Combining the Gaia DR3 proper motions, trigonometric parallax, and the radial velocity, we computed the LSR velocity components as $U_{\mathrm{LSR}} = 36.44$ km s$^{-1}$, $V_{\mathrm{LSR}} = -39.47$ km s$^{-1}$, and $W_{\mathrm{LSR}} = 30.54$ km s$^{-1}$. To calculate the Galactic orbital parameters, we utilised the galpy library \cite{Bovy2015}, a Python-based tool for Galactic dynamics. The Milky Way was modelled using the galpy potential MWPotential2014, which incorporates the gravitational influences of the bulge, disk, and halo.

The Galactic orbits of both HD 155358 and NGC 5927 were integrated backward in time over 13 Gyr using a time step of 0.05 Myr. This procedure allowed us to compare their past orbital trajectories and investigate the possibility of a common origin.

\begin{figure*}
    \centering
    \includegraphics[width=0.87\textwidth]{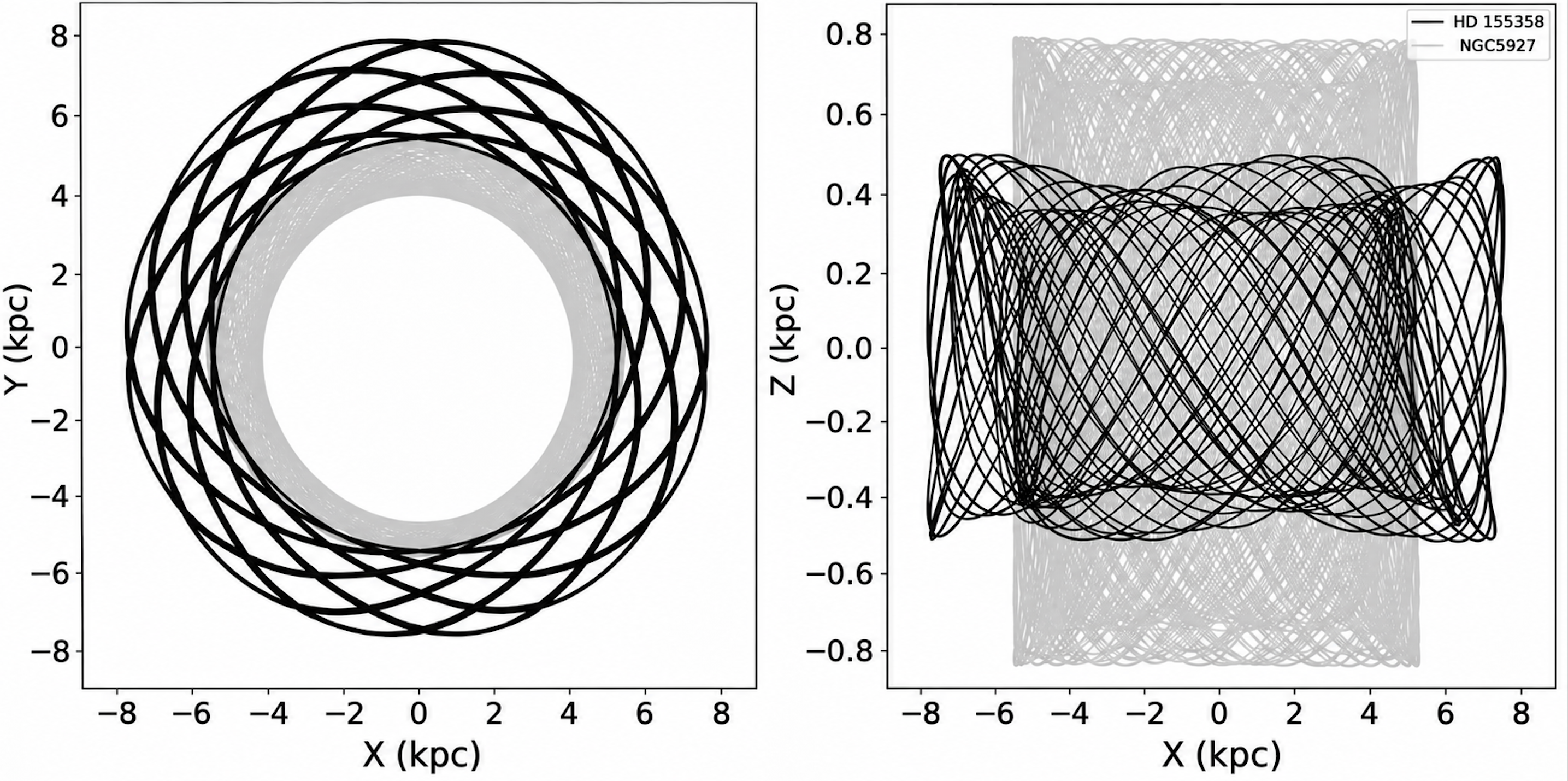}
    \caption{The Galactic orbits of HD 155358 and NGC 5927 are shown in the Galactic $X$--$Y$ (left) and $X$--$Z$ (right) planes. The black lines represent the orbit of HD 155358, while the gray lines show the orbits of NGC 5927.}
    \label{fig:orbit}
\end{figure*}

The resulting orbit of HD 155358 is notably eccentric ($e = 0.22$), with a perigalactic distance of $R_{\mathrm{peri}} = 5287$ pc and an apogalactic distance of $R_{\mathrm{apo}} = 8319$ pc. The star reaches a maximum height above the Galactic plane of $Z_{\mathrm{max}} = 523$ pc. The mean orbital radius is $R_{\rm m} = 6803$ pc, while the guiding radius is $R_{\mathrm{guide}} = 6438$ pc. The orbital projections in the Galactic plane and the vertical direction are shown in Figure~\ref{fig:orbit}. Given the metal-poor and ancient nature of HD 155358, we investigated the possibility of a GC origin by comparing its orbital actions and integrals of motion with those of known Milky Way GCs. As illustrated in the probability matrix (right panel of Figure~\ref{fig:age_estimation}), HD 155358 shows a strong kinematic and spatial correlation with NGC 5927.
The spatial overlap probability is notably high ($P(\theta) = 95\%$), and the velocity vector alignment yields $P(v) = 86\%$. The combined origin probability, $P(\mathrm{origin} \mid \theta, v) = 82\%$, identifies NGC 5927 as the most probable candidate for a common origin, as detailed in Table \ref{tab:gc_probabilities}. Propagating the uncertainties in the GC proper motions, the adopted Galactic potential (MWPotential2014), and the present-day phase-space coordinates of HD 155358, we estimate a conservative 1\(\sigma\) confidence interval of approximately \(\pm10\%\) on this probability. This uncertainty does not change the identification of NGC 5927 as the most likely candidate among the GCs considered.

We note that MWPotential2014 represents a static, axisymmetric Galactic potential and therefore does not account for the time evolution of the Galactic gravitational field, including changes associated with the Galactic bar and spiral arms. Consequently, the backward-integrated orbits over several Gyr should be interpreted as approximate reconstructions of the objects' dynamical histories. These limitations introduce uncertainties into the reconstruction of their past trajectories and should be considered when interpreting the possible association between HD 155358 and NGC 5927.

The high probability of association makes NGC 5927 the most likely candidate for the birth environment of HD 155358, which may subsequently have been dynamically ejected or tidally stripped into the Galactic field.

\subsection*{\sc Selection of Globular Cluster Candidates and Association Estimates}

To investigate the possible globular cluster (GC) origin of HD 155358, we examined a comprehensive sample of 170 Galactic GCs with available astrometric and kinematic data compiled from the literature. The orbital trajectories of HD 155358 and the GCs were integrated backward in time over 13 Gyr using the same Galactic potential. Potential associations were identified by searching for close encounters within a distance of five times the tidal radius ($5R_{\mathrm{t}}$) of each GC. Thus, the five GCs discussed in this study represent the most promising candidates identified from the broader sample, rather than a pre-selected group based on metallicity, age, or present-day distance.

At each time step, the three-dimensional spatial separation ($\Delta\theta$) and relative velocity ($\Delta\nu$) between HD 155358 and each GC were calculated as
\begin{equation}
\Delta\theta = \sqrt{(X_{\rm s}-X_{\rm GC})^2+(Y_{\rm s}-Y_{\rm GC})^2+(Z_{\rm s}-Z_{\rm GC})^2},
\end{equation}

\begin{equation}
\Delta\nu = \sqrt{(U_{\rm s}-U_{\rm GC})^2+(V_{\rm s}-V_{\rm GC})^2+(W_{\rm s}-W_{\rm GC})^2}.
\end{equation}
The spatial and velocity association measures were estimated using Gaussian functions:
\begin{equation}
P(\theta) = \frac{1}{\sqrt{2\pi R_{\rm tidal}}}
\exp\left(-\frac{(\Delta\theta)^2}{2R_{\rm tidal}}\right),
\end{equation}

\begin{equation}
P(\nu) = \frac{1}{\sqrt{2\pi V_{\rm escape}}}
\exp\left(-\frac{(\Delta\nu)^2}{2V_{\rm escape}}\right),
\end{equation}
where $R_{\rm tidal}=5R_{\rm t}$ and $V_{\rm escape}$ is the GC escape velocity. The combined association measure was calculated as
\begin{equation}
P(\mathrm{origin}\mid\theta,\nu)=P(\theta)\times P(\nu).
\end{equation}

These quantities represent Gaussian-based measures of spatial and kinematic similarity, rather than independently calibrated Bayesian probabilities of a common origin. The combined value is therefore interpreted as an association measure based on the adopted spatial and velocity criteria. Measurement uncertainties in the parallaxes, proper motions, and radial velocities of HD 155358 and the GCs were propagated through the orbital calculations and association estimates using a Monte Carlo approach. When multiple encounters occurred between HD 155358 and the same GC over consecutive time steps, their contributions were aggregated to obtain cumulative association values. For encounters at distinct epochs, the highest association value was retained for comparison. This approach follows the methodology described in our previous study \cite{Cinar2025}.
 
\section*{\sc Summary and Discussion}
 
As a relatively bright, metal-poor star, HD 155358 has served as a target in various exoplanet and stellar population surveys, with literature effective temperatures ranging from 5700 K to 5950 K, surface gravities between 4.10 and 4.40 cgs, and metallicities spanning $-0.50$ to $-0.70$ dex. Our derived parameters ($T_{\mathrm{eff}} = 5920 \pm 105$ K, $\log g = 4.23 \pm 0.20$ dex, and $[\mathrm{Fe/H}] = -0.59 \pm 0.09$ dex) show excellent agreement with this high-resolution literature median. The consistency in our microturbulent velocity determination ($v_{\mathrm{mic}} = 1.17$ km s$^{-1}$) further strengthens the reliability of the derived abundances. Unlike some previous studies that relied solely on photometric temperatures or lower-resolution spectra, our synthesis of LTE/MOOG analysis and Gaia DR3 astrometric constraints provides a highly homogenised set of parameters for this ancient star ($\tau = 12.05 \pm 0.70$ Gyr).
 
The Galactic population membership of HD 155358 was assessed using a combination of its kinematic properties and position in the Toomre diagram. With a total spatial velocity of $S_{\mathrm{LSR}} \approx 61.80$ km s$^{-1}$, the star resides in the kinematic transition zone between the thin- and thick-disk populations.
 
When evaluated using the probabilistic kinematic criteria based on Gaussian velocity ellipsoids \cite{Bensby2003, Bensby2014}, we computed relative population probability ratios of $\mathrm{TD/D} = 0.105$ and $\mathrm{TD/H} = 2.75\times10^{3}$. According to the strict Bensby classification scheme ($\mathrm{TD/D} > 10$ for a high-probability thick disk star and $\mathrm{TD/D} < 0.1$ for a high-probability thin disk star), this places HD~155358 just outside the thin disk boundary, within the kinematically ambiguous transition zone rather than as an unambiguous thick disk member on this criterion alone.

The high $\mathrm{TD/H}$ ratio strongly favours a thick-disk interpretation over a halo classification, although it does not completely exclude a halo origin. The star's enhanced $[\mathrm{Mg/Fe}] = 0.16 \pm 0.12$ dex, metal-poor nature ($[\mathrm{Fe/H}] = -0.59$ dex), old age ($>12$ Gyr), and eccentric, vertically extended orbit ($e = 0.22$, $Z_{\mathrm{max}} = 523$ pc) are consistent with the properties of an old thick-disk population. While the kinematic classification based on the TD/D ratio alone remains inconclusive, we adopt a thick-disk classification based on the combined evidence from its kinematics, orbital properties, and chemical composition. We emphasize that this population classification is independent of the assessment of a possible globular cluster origin.

\begin{table*}[htbp]
\centering
\small
\caption{Galactic coordinates, spatial ($P(\theta)$), kinematic ($P(v)$), and combined association ($P(\mathrm{association})$) measures of the five most likely GCs associated with HD 155358, together with their literature-derived metallicities, ages, and [Mg/Fe] abundances.}
\label{tab:gc_probabilities}
\begin{tabular}{lccccccccc}
\hline\hline
Name & $l$ & $b$ & $P(\theta)$ & $P(v)$ & $P(\mathrm{association})$ & $\mathrm{[Fe/H]}$ & Age & $\mathrm{[Mg/Fe]}$ & Ref. \\
 & ($^\circ$) & ($^\circ$) & (\%) & (\%) & (\%) & (dex) & (Gyr) & (dex) & \\
\hline
NGC 5927  & 326.604 &   4.860 & 95 & 86 & 82 & $-0.42 \pm 0.03$ & $12.33 \pm 0.14$ & $0.09 \pm 0.04$ & \cite{MuraGuzman2023}, \cite{MuraGuzman2023}, \cite{Dias2016} \\
NGC 5139  & 309.102 &  14.968 & 82 & 74 & 60 & $-1.65$          & $13.00$          & $0.43 \pm 0.22$ & \cite{Villanova2014}, \cite{Villanova2014}, \cite{Koleva2008} \\
NGC 6356  &   6.724 &  10.220 & 85 & 70 & 59 & $-0.55 \pm 0.04$ & $11.35 \pm 0.41$ & $0.12 \pm 0.04$ &  \cite{Dias2016}, \cite{Koleva2008},  \cite{Dias2016} \\
NGC 2808  & 282.193 & -11.253 & 96 & 57 & 55 & $-0.92 \pm 0.07$ & $11.20$          & $0.22 \pm 0.04$ & \cite{Kovalev2019}, \cite{Kovalev2019},  \cite{Dias2016} \\
NGC 6760  &  36.108 &  -3.924 & 89 & 60 & 53 & $-0.75$          & --               & --              & \cite{Sousa2024}, --, -- \\
\hline
HD 155358 & 56.284 & 34.774 & -- & -- & -- & $-0.59 \pm 0.09$ & 12.05 $\pm$ 0.70 & 0.16 $\pm$ 0.12 & This study \\
\hline
\end{tabular}
\end{table*}
 
While tidal stripping is a well-established mechanism for mass loss in GCs, dynamical ejections due to three-body interactions, core collapse, or external perturbations can also release stars into the Galactic field. Given the old age and metal-poor nature of HD 155358, we investigated the possibility of a past dynamical association with Galactic GCs.

By integrating the Galactic orbits of both HD 155358 and the Galactic GCs backward in time over 13 Gyr, we evaluated their spatial and kinematic proximity throughout their orbital evolution. Our association matrix (Figure \ref{fig:age_estimation}, right panel) reveals a strong spatial and kinematic correspondence between HD 155358 and NGC 5927. The spatial association measure is $P(\theta) = 95\%$, while the velocity association measure is $P(v) = 86\%$. Their combined association measure, $P(\mathrm{association}\mid\theta,v) = 82\%$, identifies NGC 5927 as the strongest candidate among the examined clusters. These values represent measures of spatial and kinematic similarity rather than a formally calibrated probability of common origin.

The derived stellar metallicity of \(-0.59\) dex is slightly lower than the mean metallicity of NGC 5927 (\(\sim -0.42\) dex; Mura-Guzman et al. 2023), corresponding to a difference of \(\Delta\)[Fe/H] \(\sim 0.17\) dex. Although this offset is larger than the typical internal Fe spread observed in monometallic globular clusters, several factors should be considered: (i) the abundance scales of our LTE/MOOG analysis and the literature measurements for NGC 5927 may contain systematic differences at the \(\sim0.1\) dex level; and (ii) the uncertainty in our derived metallicity ($\pm$0.09 dex) partially contributes to the observed difference. However, the available evidence does not establish that the internal iron spread of NGC 5927 is sufficient to account for the entire metallicity difference.

The chemical difference between HD 155358 and NGC 5927, together with the limitations of the adopted static Galactic potential, should be considered when interpreting their possible association. Although non-axisymmetric structures, such as the Galactic bar and spiral arms, may have influenced the star's orbital evolution and possible migration from the inner Galaxy, this remains a hypothesis that cannot be tested with the present axisymmetric model. Further investigation using time-dependent and non-axisymmetric Galactic potentials, while accounting for uncertainties in the initial conditions, is required to assess this possibility.

Furthermore, an alternative origin associated with an accreted dwarf galaxy cannot be excluded. HD 155358 may have originally belonged to a dwarf galaxy that was subsequently accreted by the Milky Way, becoming part of its field-star population through hierarchical assembly. This scenario provides a possible alternative to the proposed GC association, although distinguishing between these progenitor scenarios requires further investigation, particularly through a more comprehensive assessment of the star's chemical abundance pattern and orbital properties. The possible contribution of dynamically ejected or tidally stripped GC stars to the metal-poor field-star population remains an important subject in Galactic archaeology. Extending this methodological framework to larger samples using upcoming Gaia DR4 astrometry and next-generation surveys (e.g., 4MOST and WEAVE) will help investigate the contribution of GC escapees to the local stellar population.

\section*{\sc acknowledgement}
We thank the anonymous referee for the helpful comments and suggestions. This work was presented as an oral presentation at the \textit{32nd Young Scientists' Conference on Astronomy and Space Physics (YSC-32)}, Kyiv, Ukraine, and was supported by TÜBİTAK under Project No. MFAG-121F265 and the Scientific Research Projects Coordination Unit of Istanbul University under Project No. 40044. D. C. Çınar was supported by a doctoral scholarship from the Scientific and Technological Research Council of Türkiye (TÜBİTAK) through the BİDEB 2211 – National PhD Scholarship Program. This research made use of NASA's Astrophysics Data System (ADS), the SIMBAD Astronomical Database, and the NASA/IPAC Infrared Science Archive.


\end{multicols}
\end{document}